\documentclass[aps,prc,twocolumn,superscriptaddress,amsmath,amssymb]{revtex4-2}

\usepackage{graphicx}
\usepackage{bm}
\usepackage{xcolor}
\definecolor{linkblue}{HTML}{1D4E89}
\definecolor{citeteal}{HTML}{0F7B6C}
\definecolor{urlplum}{HTML}{A23B72}
\usepackage[colorlinks=true, breaklinks=true, linkcolor=linkblue, citecolor=citeteal, urlcolor=urlplum]{hyperref}

\newcommand{\psx}{\psi_x^{cm_{j_{xA}},m_b,j_{\rm in}}}
\newcommand{\qx}{q^{cm_{j_{xA}},m_b,j_{\rm in}}}
\newcommand{\Mx}{M_\lambda^{m_{j_{xA}},m_b,j_{\rm in}}}
\newcommand{\summ}{\sum_{m_{j_{xA}}m_am_Am_b}}
\newcommand{\summd}{\sum\limits_{\substack{m_{j_{xA}}m_a\\ m_Am_b}}}
\begin{document}

\title{Does a compound nucleus formed in a $(d,pX)$ surrogate reaction decay like one formed by a neutron?}

\author{Jin Lei}
\email{jinl@tongji.edu.cn}
\affiliation{School of Physics Science and Engineering, Tongji University, Shanghai 200092, China}
\affiliation{Southern Center for Nuclear-Science Theory (SCNT), Institute of Modern Physics, Chinese Academy of Sciences, Huizhou 516000, Guangdong Province, China}

\date{\today}

\begin{abstract}
\begin{description}
\item[Background] The surrogate method infers neutron-induced cross sections, such as capture, from the measured decay of a compound nucleus formed in another reaction, such as $(d,pX)$, in which only the proton is detected. It assumes that the decay depends only on the excitation energy, spin, and parity of the compound nucleus, not on how it was formed. Each compound level does decay independently of its formation, but a decay probability at given energy, spin, and parity is an average over many levels, weighted by how strongly each level is formed. Near the neutron separation energy the neutron width, the rate at which a level emits a neutron, varies strongly from one level to the next. A neutron forms each level in proportion to its neutron width, and the resulting average differs from the ratio of average widths in the Hauser-Feshbach formula. The ratio of the two is the width-fluctuation correction of neutron-induced reactions.
\item[Purpose] To determine with which weights $(d,pX)$ forms the levels. If it forms them as a neutron does, the correction of the neutron-induced reaction applies. If it forms them independently of all their widths, as feeding by the $\beta$ decay of a neighboring nucleus does, a different correction applies. The independence of formation and decay holds for each level and says nothing about these weights, and previous surrogate analyses have used either no correction or the correction for formation independent of the widths. The question has stayed open because reaction theory gives only energy-averaged formation cross sections, which appear to say nothing about individual levels.
\item[Method] I use the energy-averaged wave function of the neutron in $(d,pX)$, which the nonelastic-breakup theory provides, to determine what fraction of the formation has the weights of a neutron. In the region where the neutron is absorbed, I compare its shape with that of the wave function of a free neutron in the same partial wave. The part of the absorption carried by the component of the breakup-neutron wave function that has the shape of the free-neutron wave is the fraction of the formation that has the weights of a neutron. I apply the method to $^{238}$U$(d,pX)$ at deuteron energies of 15 and 18 MeV, with a spherical optical potential.
\item[Results] The comparison shows two regimes, separated by the centrifugal barrier of the neutron partial wave. At low orbital angular momentum the deuteron is absorbed at the nuclear surface, so the breakup source acts at and beyond the surface, and where the neutron is absorbed the breakup wave function is the free-neutron wave times a constant. At the low spins, which carry almost all of the population, the formation departs from the weights of a neutron by about 1\%. At high orbital angular momentum a free neutron reaches the nucleus only by tunneling through the barrier, whereas the deuteron carries the neutron in $(d,pX)$ past it, and the two waves differ. The same barrier makes the width of these levels in the neutron entrance channel negligible, so the difference does not affect their decay. Within about 1 MeV of the neutron separation energy, the $\gamma$-decay probability calculated with these weights differs by tens of percent from the values obtained without width fluctuations or for levels formed independently of their widths, the choices of previous analyses. Higher in energy, where many more channels are open, the three agree.
\item[Conclusions] The reaction $(d,pX)$ departs from formation by a neutron only where the departure cannot reach the decay. The compound nucleus it forms therefore decays, at each spin and parity, with the width-fluctuation correction of the neutron-induced reaction, and a surrogate analysis of $(d,pX)$ data has to use this correction on the surrogate side. This agreement follows from the breakup mechanism, not from the assumption of the surrogate method, and has to be established separately for other surrogate reactions.
\end{description}
\end{abstract}

\maketitle

\section{Introduction}
\label{sec:intro}

Neutron-capture cross sections on short-lived nuclei are needed for nucleosynthesis and for applications, and most of them cannot be measured directly because no target can be made. The surrogate method replaces the neutron by a reaction that can be performed, for example $A(d,p)B^*$, which produces the same compound nucleus $B^*=A+n$ and in which the energy of the outgoing proton determines the excitation energy of $B^*$~\cite{Escher2012}. The measured quantity is the probability that $B^*$ decays into a channel $\chi$, such as $\gamma$ emission or fission, in coincidence with the proton. In its simplest form, which applies when the two reactions populate the same spin-parity distribution or the decay is independent of spin and parity, the neutron-induced cross section is then the product of a calculated cross section for the formation of $B^*$ by the neutron and of this decay probability. The product form is that of the Hauser-Feshbach description of compound-nucleus reactions~\cite{Hauser1952}. It rests on the assumption that the decay of the compound nucleus does not depend on how it was formed, the Bohr hypothesis~\cite{Bohr1936,Escher2012}. The method has been applied to capture on unstable and stable nuclei with $(p,d)$ and $(d,p)$ reactions~\cite{Escher2018,Ratkiewicz2019}, to simultaneous fission and capture measurements~\cite{Ducasse2016,PerezSanchez2020}, and recently in inverse kinematics at a storage ring~\cite{Sguazzin2025}.

Two things distinguish the compound nucleus made in a surrogate reaction from the one made by a neutron. The first is the distribution of spins and parities. A neutron of the energies relevant for capture is absorbed mainly in low partial waves. At deuteron energies of 15 MeV or more the $(d,p)$ reaction populates higher neutron orbital angular momenta. The mismatch between the two spin-parity distributions is large for capture~\cite{Forssen2007,Escher2010}, which is why the surrogate reaction has to be modeled. Above the neutron separation energy $S_n$ the neutron is not left in a bound state, and the reaction is the inclusive $(d,pX)$. Its spin-parity distribution is obtained from the theory of nonelastic breakup, the part of the breakup in which the neutron is absorbed by the target~\cite{Udagawa1981,Ichimura1985,Lei2015a,Lei2015b,Potel2015,Potel2017,Ducasse2016,Lei2019a,Lei2019b,Lei2025post}.

The second is the weight with which the individual levels of a given spin and parity are formed. It is less often discussed and is the subject of this paper. Near $S_n$ the compound nucleus has many levels of each spin and parity within the energy resolution of an experiment. Each level, once formed, decays with branching ratios fixed by its own widths, whatever reaction formed it. An experiment measures an average over the levels, in which each counts with the weight with which the reaction forms it, and when the widths fluctuate from level to level the average depends on these weights. A neutron forms preferentially the levels that have a large width in its entrance channel. A process unrelated to the widths, such as $\beta$ decay, does not, and close to $S_n$ the two give different $\gamma$ branching ratios~\cite{Moldauer1975,Hofmann1975,Verbaarschot1985,Mitchell2010,Gorton2025}. The surrogate method assumes that the averaged branching ratio at each spin and parity is the same for the surrogate reaction and for the neutron. This is the Bohr hypothesis applied to the average, and it is a statement about the weights.

In $A(d,pX)$ the compound nucleus is not formed by a free neutron. The neutron is absorbed by $A$ in the same step in which the proton is emitted. The question addressed here is whether this neutron forms the levels as a free neutron does, or with weights unrelated to their widths, or in between. The question has been posed~\cite{Kerman1979,Escher2012} and has not been answered by a calculation. Analyses of surrogate data have used either the ratio of average widths, which ignores the fluctuations~\cite{Forssen2007}, or a correction that corresponds to weights unrelated to the widths~\cite{Bouland2019,Bouland2020,Thapa2026}. One reason why no calculation exists is that the theory of the surrogate reaction gives energy-averaged formation cross sections, which appear to carry no information on how individual levels are formed.

In this paper I answer the question with the Ichimura-Austern-Vincent (IAV) model of nonelastic breakup~\cite{Ichimura1985}. The model is energy averaged, yet it already provides what decides the question, the wave function of the neutron in $(d,pX)$, propagated in the neutron-target optical potential. Its absorption gives the nonelastic breakup and its spin-parity distribution. In the region where the neutron is absorbed, I compare this wave function with the scattering wave of a free neutron in the same partial wave. The more alike the two are, the more closely the neutron in $(d,pX)$ forms the levels as a free neutron does. The step from this comparison to the decay is exact when the two waves are proportional where the neutron is absorbed, and the reaction studied here lies close to that case.

The application is $^{238}$U$(d,pX)$ at deuteron energies of 15 and 18 MeV, the reaction measured at 15 MeV in Ref.~\cite{Ducasse2016}, for excitation energies from $S_n+0.5$ to $S_n+1.5$ MeV. The result is that the neutron in $(d,pX)$ forms the levels almost as a free neutron does. The $\gamma$-decay probability calculated with the computed weights differs by a fraction of a percent from the one calculated with the neutron-induced branching ratios, and just above $S_n$ it differs by tens of percent from the ones calculated with the choices of previous analyses. This agreement is a property of the reaction. At low orbital angular momentum the absorption of the neutron in $(d,pX)$ is carried almost entirely by its component along the free-neutron wave. The two waves differ at high orbital angular momentum, where a free neutron must tunnel through the centrifugal barrier while the deuteron carries the neutron in $(d,pX)$ past it, and the same barrier makes the neutron width of these levels negligible, so that the difference does not reach the decay. The agreement is not a consequence of the Bohr hypothesis, which near $S_n$ fails between formation by a neutron and formation unrelated to the widths.

The paper is organized as follows. Section~\ref{sec:weights} defines the branching ratios and describes previous treatments, Sec.~\ref{sec:theory} makes the comparison of the two wave functions quantitative and states how it determines the decay, Sec.~\ref{sec:u238} gives the results for $^{238}$U, Sec.~\ref{sec:discussion} states the conditions under which they hold, and Sec.~\ref{sec:summary} summarizes.

\section{Formation weights and branching ratios}
\label{sec:weights}

A measurement averages over the compound levels $\lambda$ of a given spin and parity in an energy interval. I denote the spin and parity of a level by $j_{xA}^\pi$, where $j_{xA}$ is the total angular momentum of the neutron and the target, which is the spin of the compound nucleus. A channel $c$ is one way in which the compound nucleus can be formed or can decay, specified completely enough that different channels are different final states. A neutron channel is fixed by the state of the target left behind and by the partial wave of the neutron. The $\gamma$ transitions and the fission paths are further channels. Level $\lambda$ has a partial width $\Gamma_{\lambda c}$ in every open channel $c$, proportional to the rate at which it decays into that channel, and a total width $\Gamma_\lambda=\sum_{c'}\Gamma_{\lambda c'}$.

A reaction forms level $\lambda$ with a weight $w_\lambda$, its formation cross section integrated over the resonance, and the level decays into the observed channel $\chi$, for instance $\gamma$ emission or fission, with probability $\Gamma_{\lambda\chi}/\Gamma_\lambda$. The probability that the compound nucleus formed by this reaction at the given excitation energy and $j_{xA}^\pi$ decays into $\chi$ is
\begin{equation}
G_\chi=\frac{\sum_\lambda w_\lambda\,\Gamma_{\lambda\chi}/\Gamma_\lambda}{\sum_\lambda w_\lambda} ,
\label{eq:Gw}
\end{equation}
with $\lambda$ running over the levels of that $j_{xA}^\pi$ in the interval. I call $G_\chi$ the branching ratio. Equation~(\ref{eq:Gw}) holds for isolated levels, narrow compared with their spacing, as opposed to overlapping resonances. It is used in this section because it shows the argument most simply, and Sec.~\ref{sec:theory} gives the general definitions.

The neutron-induced cross section into channel $\chi$ is the sum over $j_{xA}^\pi$ of the cross section for forming the compound nucleus by the neutron times $G_\chi$. The decay probability measured in a surrogate reaction is the sum over $j_{xA}^\pi$ of $G_\chi$ weighted with the population of each $j_{xA}^\pi$, the share of the compound formation in that spin and parity. The surrogate method assumes that the two sums contain the same $G_\chi$, although the compound nucleus is formed by the neutron in the first and by the surrogate reaction in the second. The name Bohr hypothesis is given to two different statements. The first concerns a single level. Once formed, the level decays with the branching ratios $\Gamma_{\lambda\chi}/\Gamma_\lambda$ fixed by its own widths, whatever reaction formed it. This is part of the statistical description and is assumed throughout. The second concerns the average of Eq.~(\ref{eq:Gw}). It states that $G_\chi$ is the same for every reaction that forms the compound nucleus at the given excitation energy and $j_{xA}^\pi$, and it is the statement the surrogate method needs. In this paper the Bohr hypothesis means the second statement. It does not follow from the first, because $G_\chi$ depends on the weights $w_\lambda$. It holds among reactions whose weights are unrelated to the widths of the levels, and it can fail between such a reaction and one whose weights follow a width.

Three values of $G_\chi$ appear in what follows. Each is Eq.~(\ref{eq:Gw}) evaluated for one choice of the weights. With $\langle\cdots\rangle$ the unweighted average over the levels, they are
\begin{align}
G_\chi^{\rm HF}&=\frac{\langle\Gamma_{\lambda\chi}\rangle}{\langle\Gamma_\lambda\rangle} ,\label{eq:GHF}\\
G_\chi^{\rm ind}&=\Big\langle\frac{\Gamma_{\lambda\chi}}{\Gamma_\lambda}\Big\rangle ,\label{eq:Gind}\\
G_\chi^{(n)}&=\frac{\langle\Gamma_{\lambda c}\,\Gamma_{\lambda\chi}/\Gamma_\lambda\rangle}{\langle\Gamma_{\lambda c}\rangle} .\label{eq:Gn}
\end{align}
The first is the ratio of average widths, the branching ratio of the Hauser-Feshbach formula. Equation~(\ref{eq:Gw}) gives it for weights proportional to the total width, $w_\lambda\propto\Gamma_\lambda$, and for any weights when $\Gamma_{\lambda\chi}/\Gamma_\lambda$ is the same for all levels. The second follows, on average over many levels, for weights that are statistically independent of all the widths, and exactly for equal weights. I call this case uncorrelated formation. The third follows for weights proportional to the partial width in one channel $c$, $w_\lambda\propto\Gamma_{\lambda c}$, which is formation by a neutron in that channel. The cross section for forming an isolated level through a channel, integrated over the resonance, is proportional to the width of the level in that channel. In this paper the neutron width of a level means this partial width in the one channel $c$ through which the neutron enters, with the target in its ground state. It is not the sum over all open neutron channels. The width-fluctuation correction of a given way of forming the compound nucleus means the ratio of its $G_\chi$ to $G_\chi^{\rm HF}$.

Other ways of forming the same $B^*$ have different weights. When it is formed through another two-body channel, such as a proton or $\alpha$ channel or photon absorption by the compound nucleus in its ground state, $w_\lambda$ is proportional to the width of the level in that channel. When it is fed by the $\beta$ decay of a neighboring nucleus, $w_\lambda$ is set by the $\beta$ matrix element of the level. In the statistical model the width of a level in one channel is statistically independent of its width in another, as long as the two channels are not coupled directly, which means by a direct reaction that does not pass through the compound levels. The $\beta$ matrix element of a level is likewise taken to be independent of all its widths. Neither way of formation favors levels with large neutron widths. Feeding by $\beta$ decay, which favors no channel at all, is uncorrelated formation and gives $G_\chi^{\rm ind}$.

The three branching ratios of Eqs.~(\ref{eq:GHF}) to (\ref{eq:Gn}) differ only because the total width varies from level to level. When many channels of comparable strength are open, the total width is a sum of many independent terms and is nearly the same for every level. The three weights then give the same branching ratio. The one exception is the decay back into the entrance channel under formation by a neutron. A level with a large $\Gamma_{\lambda c}$ is both formed more often and more likely to emit the neutron back into channel $c$, so that this decay stays enhanced however many channels are open.

Within about 1 MeV of $S_n$ the width for neutron emission is not spread over many channels. A few neutron channels carry most of it, and the partial width of a level in a single channel follows the Porter-Thomas distribution~\cite{Porter1956}. This is the distribution of the square of a Gaussian amplitude with zero mean, a $\chi^2$ distribution with one degree of freedom, and its standard deviation is $\sqrt2$ times its mean. The same holds near the threshold of any particle channel, but in the heavy nuclei considered here charged particles are held back by the Coulomb barrier, and the neutron is the only particle emitted.

How the three branching ratios compare with one another is known from the statistical theory. Consider $\gamma$ decay. Close to $S_n$, and leaving fission aside, a level decays either by $\gamma$ emission or by neutron emission, so that its total width $\Gamma_\lambda$ is the sum of its $\gamma$ width $\Gamma_{\lambda\gamma}$ and its widths in the open neutron channels. The $\gamma$ width is a sum over many transitions and hardly fluctuates, while the widths in the neutron channels fluctuate strongly. The levels therefore differ in their total width, and the $\gamma$ branching ratio $\Gamma_{\lambda\gamma}/\Gamma_\lambda$ is largest for the narrowest levels. Weights proportional to the total width count these narrow levels least, and equal weights count them in full, so that $G_\gamma^{\rm ind}>G_\gamma^{\rm HF}$~\cite{Gorton2025}. Weights proportional to $\Gamma_{\lambda c}$ favor the levels that return the neutron to the entrance channel. Compound elastic scattering, this return of the neutron to the channel through which it entered, is enhanced, and every other decay is reduced relative to uncorrelated formation. As long as the widths of a level in different channels fluctuate independently of one another, $G_\gamma^{(n)}<G_\gamma^{\rm ind}$~\cite{Moldauer1975,Hofmann1975,Verbaarschot1985,Mitchell2010}. Whether $G_\gamma^{(n)}$ lies above or below $G_\gamma^{\rm HF}$ depends on the entrance channel. It lies below when the entrance channel dominates the total width, and it can lie above when other neutron channels make the total width fluctuate.

The two inequalities have different meanings. The first does not concern the Bohr hypothesis. It compares a formula with one way of forming the compound nucleus, and all uncorrelated formations share the same $G_\chi^{\rm ind}$. The second is the failure of the Bohr hypothesis. Two ways of forming the same compound nucleus give different branching ratios, although each level decays independently of its formation.

The surrogate method measures the decay of the compound nucleus formed in the surrogate reaction and uses it for the compound nucleus formed by a neutron. In the form in which it is commonly applied it thereby assumes that the two have the same $G_\chi$ at each $j_{xA}^\pi$, which is the Bohr hypothesis applied to these two reactions. Because the two reactions populate the $j_{xA}^\pi$ in different proportions, the measured probability is not used directly. A decay model is fitted to it, and the model has to compute $G_\chi$ for the surrogate reaction with some choice of weights. By Eq.~(\ref{eq:Gw}) the assumption is correct if the surrogate reaction forms the levels with weights proportional to their widths in the neutron entrance channel, or if the widths do not fluctuate. It is also correct for weights unrelated to the widths when the entrance channel carries a negligible part of the total width, because $G_\chi^{(n)}$ and $G_\chi^{\rm ind}$ then coincide for every decay other than the return to the entrance channel. Near $S_n$ the widths fluctuate and the entrance channel is strong for the low spins, and the assumption becomes a question about the weights of the surrogate reaction.

For the neutron in $(d,pX)$ the two limits are $G_\chi^{(n)}$ and $G_\chi^{\rm ind}$. Kerman and McVoy~\cite{Kerman1979} derived, for overlapping resonances, a fluctuation cross section for two-step reactions, in which a direct reaction deposits a nucleon in the compound nucleus and the compound nucleus then decays. One of its terms contains the covariance between the formation amplitude and the decay amplitude of the levels, the quantity that separates the two limits. They gave a formal expression for it and no numerical evaluation. The review of Ref.~\cite{Escher2012} leaves open whether the formation of the compound nucleus in the surrogate reaction is correlated with its decay widths.

In practice, the analysis of Ref.~\cite{Forssen2007} states that width-fluctuation corrections should in principle be included in the surrogate decay probabilities. It notes that, when the formation does not contribute to the total decay width, as in inelastic scattering used as a surrogate, the corrections apply to the branching ratios alone, which is uncorrelated formation in the present terms. It then neglects them on the surrogate side, which amounts to using $G_\chi^{\rm HF}$, and includes them only in the final neutron-induced cross section. A correction for the Porter-Thomas fluctuations~\cite{Porter1956} of the particle-emission widths was recently included for the first time in the fit of a decay model to surrogate coincidence probabilities, for $^{90}$Zr$(p,p'\gamma)$~\cite{Thapa2026}. It raises the $\gamma$-decay probability above the Hauser-Feshbach value and is introduced with reference to $\beta$-delayed neutron emission~\cite{Gorton2025}, which corresponds to uncorrelated formation in the present terms. Bouland~\cite{Bouland2019} introduced a width-fluctuation correction dedicated to the surrogate side. It is the ratio of the average of $\Gamma_{\lambda\chi}/\Gamma_\lambda$ over the levels to the ratio of average widths, with the formation taken out of the average, which is $G_\chi^{\rm ind}/G_\chi^{\rm HF}$ in the present notation. That work notes that the correlation between formation and decay depends on the direct reaction. For $(d,p)$ it calls the question more delicate and mentions the theory of Ref.~\cite{Kerman1979}. It then sets the correlation aside with the argument that just above $S_n$ the neutron width is small compared with the total width, the more so at the high spins that surrogate reactions populate. The correction enhances the radiative and fission decay probabilities by up to 100\% just above $S_n$ for fertile nuclides. It was later applied to the $\gamma$-emission probability of $^{176}$Lu formed in $^{174}$Yb$(^3{\rm He},p)$, where it raises the radiative channel by up to 10\%, and built into a prescription that converts a measured probability into a neutron-induced cross section~\cite{Bouland2020}. That prescription multiplies by the ratio of the neutron-side to the surrogate-side correction, $G_\chi^{(n)}/G_\chi^{\rm ind}$ in the present notation, averaged over the $j_{xA}^\pi$ populated by the neutron.

\section{Correlated fraction of the compound formation}
\label{sec:theory}

Consider the reaction $a+A\to b+B^*$ in which the projectile $a=b+x$ breaks up, the spectator $b$ is detected, and the participant $x$ interacts with the target $A$. For $(d,pX)$, $b$ is the proton and $x$ the neutron. The inclusive cross section for all processes in which $x$ is absorbed by $A$, the nonelastic breakup, is~\cite{Ichimura1985}
\begin{equation}
\frac{d^2\sigma}{dE_b\,d\Omega_b}=-\frac{2}{\hbar v_a}\,\rho_b(E_b)\,
\langle\psi_x|W_x|\psi_x\rangle ,
\label{eq:neb}
\end{equation}
where $v_a$ is the velocity of the projectile relative to the target, $\rho_b(E_b)=\mu_bk_b/(8\pi^3\hbar^2)$ the density of states of $b$, with $\mu_b$ and $k_b$ the reduced mass and wave number of the $b+B^*$ relative motion, and $W_x\le 0$ the imaginary part of the optical potential $U_x$ between $x$ and $A$. The function $\psi_x$ describes the relative motion of $x$ and $A$ when $b$ is observed with momentum $\bm{k}_b$,
\begin{equation}
\begin{split}
\psi_x(\bm{r}_x)&=\int\mathcal{G}_x^{(+)}(\bm{r}_x,\bm{r}_x')\,q(\bm{r}_x')\,d\bm{r}_x' ,\\
q(\bm{r}_x)&=\langle\bm{r}_x\,\xi_b^{(-)}|V_{\rm post}|\xi_a^{(+)}\phi_a\rangle ,
\end{split}
\label{eq:psix}
\end{equation}
with $\bm{r}_x$ the coordinate of $x$ relative to $A$, $\mathcal{G}_x^{(+)}=(E_x-K_x-U_x+i0)^{-1}$ the optical Green's function at the energy $E_x$ left to the $x+A$ system, $\xi_a^{(+)}$ the distorted wave of $a+A$, $\phi_a$ the ground state of the projectile, so that $\xi_a^{(+)}\phi_a$ is the distorted-wave approximation of the three-body scattering wave function, $\xi_b^{(-)}$ the distorted wave of $b$ relative to $B^*$, obtained with an optical potential $U_{bB}$, and $V_{\rm post}=V_{bx}+U_{bA}-U_{bB}$ the post-form transition operator, where $V_{bx}$ binds $b$ and $x$ in the projectile and $U_{bA}$ is the optical potential of $b+A$. I calculate the same $\psi_x$ in the prior form~\cite{Ichimura1985,Lei2015b}, because the post-form radial integrals converge slowly~\cite{Lei2025post}. Its transition operator is $V_{\rm prior}=U_x+U_{bA}-U_{aA}$, with $U_{aA}$ the optical potential of $a+A$. In the prior form $\psi_x$ is the sum of two terms~\cite{Lei2015b}. The first, introduced by Udagawa and Tamura~\cite{Udagawa1981}, is Eq.~(\ref{eq:psix}) with $V_{\rm prior}$ in place of $V_{\rm post}$. The second, introduced by Hussein and McVoy~\cite{Hussein1985}, is the overlap $\langle\bm{r}_x\,\xi_b^{(-)}|\xi_a^{(+)}\phi_a\rangle$ of the three-body wave function with the distorted wave of $b$.

The partial-wave expansion follows Ref.~\cite{Lei2023}, and I keep its notation. In the $x+A$ system the orbital angular momentum $l_x$ is coupled with the channel spin $s_{xA}$, the sum of the spins $s_x$ and $s_A$ of $x$ and of the target, to the total angular momentum $j_{xA}$ with projection $m_{j_{xA}}$. The compound nucleus formed by the absorption of $x$ has spin $j_{xA}$ and, for a neutron on a target of positive parity, parity $\pi=(-1)^{l_x}$. Since $\psi_x$ leaves the target in its ground state, its components lie in those neutron channels of Sec.~\ref{sec:weights} that have the target in its ground state. These are also the channels through which a free neutron forms the compound nucleus. From here on $c$ denotes such a channel,
\begin{equation}
c=(l_x,s_{xA};j_{xA}) ,
\label{eq:c}
\end{equation}
which I call a ground-state neutron channel. For a spin-zero target $s_{xA}=s_x$, each $j_{xA}^\pi$ contains one such channel, and parity selects one of the two values $l_x=j_{xA}\pm1/2$.

The component of $\psi_x$ in channel $c$ is a radial function $\psx(r_x)$. Besides $c$ and $m_{j_{xA}}$ it carries the spin projection $m_b$ of the detected proton and the label $j_{\rm in}=\{j_a,m_a,m_A\}$ of the initial state, with $j_a$ and $m_a$ the spin of the deuteron and its projection and $m_A$ the projection of the target spin. Different projections do not interfere. Different $m_a$, $m_A$ or $m_b$ are different initial or final states, and $W_x$ is diagonal in the channels $c$ and in $m_{j_{xA}}$. Equation~(\ref{eq:neb}) then becomes a sum of radial absorptions~\cite{Lei2023},
\begin{equation}
\begin{split}
&\frac{d^2\sigma}{dE_b\,d\Omega_b}=-\frac{2}{\hbar v_a}\,\frac{\rho_b(E_b)}{(2j_a+1)(2s_A+1)}\\
&\qquad\times\sum_c\summd\langle\psx|W_x^c|\psx\rangle ,
\end{split}
\label{eq:nebpw}
\end{equation}
where the factor in front averages over $m_a$ and $m_A$, and $W_x^c$ is the imaginary part of $U_x$ in channel $c$.
The comparison with the free-neutron wave below is made for each radial component of $\psi_x$, so their structure matters. The function $\psx$ contains the relative orbital angular momenta of the deuteron and of the proton. The source $q$ in Eq.~(\ref{eq:psix}) contains their distorted waves, and each is a sum over partial waves. The three-body channels are~\cite{Lei2023}
\begin{equation}
\begin{split}
|\alpha_{\rm in}\rangle&=|(l_a(s_bs_x)s_{bx})j_a\,(\lambda_{\rm in}s_A)j_A;JM_J\rangle ,\\
|\alpha_{\rm out}\rangle&=|(l_x(s_xs_A)s_{xA})j_{xA}\,(\lambda_bs_b)j_b;JM_J\rangle ,
\end{split}
\label{eq:alpha}
\end{equation}
where $l_a$ and $s_{bx}$ are the orbital angular momentum and the spin of the $b$-$x$ pair in the deuteron, $\lambda_{\rm in}$ is the orbital angular momentum of the deuteron relative to the target, $\lambda_b$ that of the proton relative to $B^*$, $s_b$ the proton spin, and $j_A$ and $j_b$ the angular momenta obtained by coupling $\lambda_{\rm in}$ with $s_A$ and $\lambda_b$ with $s_b$. $J$ and $M_J$ are the total angular momentum of the three-body system and its projection. When the proton is observed in the direction $\hat{\bm{k}}_b$, the radial function in channel $c$ is
\begin{equation}
\begin{split}
&\psx(r_x)=\sum_{\alpha_{\rm in},\alpha_{\rm out}}\delta_{c,\alpha_{\rm out}}
\sum_{m_{j_A}m_{j_b}}\sum_{m_{\lambda_{\rm in}}m_{\lambda_b}}\\
&\times\langle j_{xA}m_{j_{xA}}j_bm_{j_b}|JM_J\rangle\,
\langle j_am_aj_Am_{j_A}|JM_J\rangle\\
&\times(-)^{s_b+m_b}\langle\lambda_bm_{\lambda_b}s_b\,{-m_b}|j_bm_{j_b}\rangle\\
&\times\langle\lambda_{\rm in}m_{\lambda_{\rm in}}s_Am_A|j_Am_{j_A}\rangle\\
&\times Y_{\lambda_{\rm in}}^{m_{\lambda_{\rm in}}*}(\hat{\bm{k}}_a)\,
Y_{\lambda_b}^{m_{\lambda_b}}(\hat{\bm{k}}_b)\,
R_x^{\alpha_{\rm in},\alpha_{\rm out}}(r_x) ,
\end{split}
\label{eq:coh}
\end{equation}
where $\delta_{c,\alpha_{\rm out}}$ keeps the outgoing channels that contain $c$, the sum over $\alpha_{\rm in}$ and $\alpha_{\rm out}$ includes $J$ and $M_J$, $\hat{\bm{k}}_a$ is the beam direction, and $R_x^{\alpha_{\rm in},\alpha_{\rm out}}(r_x)$ is $r_x$ times the radial function of each pair of channels in Eq.~(51) of Ref.~\cite{Lei2023}. The sum over $\lambda_{\rm in}$ and $\lambda_b$ in Eq.~(\ref{eq:coh}) is coherent. It is inside the matrix element of Eq.~(\ref{eq:nebpw}), and the interference of the partial waves gives the dependence on the proton angle. After integration over the proton angle the spherical harmonics of $\hat{\bm{k}}_b$ are orthogonal. The integrated cross section does not depend on the beam direction, so that it can be averaged over $\hat{\bm{k}}_a$ as well, and the spherical harmonics of $\hat{\bm{k}}_a$ become orthogonal too. The interference then vanishes, and the energy spectrum is~\cite{Lei2023}
\begin{equation}
\begin{split}
\frac{d\sigma}{dE_b}&=-\frac{1}{2\pi\hbar v_a}\,\frac{\rho_b(E_b)}{(2j_a+1)(2s_A+1)}\\
&\quad\times\sum_{\alpha_{\rm in}}\sum_{\alpha_{\rm out}}\langle R_x^{\alpha_{\rm in},\alpha_{\rm out}}|W_x^c|R_x^{\alpha_{\rm in},\alpha_{\rm out}}\rangle .
\end{split}
\label{eq:nebE}
\end{equation}

The nonelastic breakup in which the compound nucleus is formed with spin $j_{xA}$ and parity $\pi$ is the sum of the terms whose channel $c$ has these quantum numbers. Its share of the total,
\begin{equation}
\begin{split}
F(j_{xA}^\pi)&=\frac{\sum_{c\in j_{xA}^\pi}N_c}{\sum_c N_c} ,\\
N_c&=\summd\langle\psx|W_{\rm fus}^c|\psx\rangle ,
\end{split}
\label{eq:F}
\end{equation}
is the spin-parity population of the compound nucleus that the surrogate analysis needs~\cite{Potel2015}, with $N_c$ the compound formation in channel $c$ summed over the spin projections. Here $W_{\rm fus}^c$ is the part of the neutron-target optical potential that describes the formation of the compound nucleus. The complete imaginary part $W_x^c$ also describes the loss of flux to direct inelastic channels, and the separation of $W_{\rm fus}^c$ from it is model dependent~\cite{Udagawa1985,Potel2017,Ducasse2016}. Section~\ref{sec:u238} uses two choices, $W_{\rm fus}^c=W_x^c$, which counts all absorption as compound formation, and a separate compound-formation potential. In both, as in Ref.~\cite{Udagawa1985}, the wave function $\psi_x$ is computed with the complete $U_x$, and $W_{\rm fus}^c$ enters only the matrix elements. The population is the fraction of the absorption carried by $j_{xA}^\pi$, and its sum over $j_{xA}^\pi$ is one. It depends on the proton energy, which fixes the excitation energy $E^*$ of $B^*$.

\begin{figure*}
\includegraphics[width=0.78\textwidth]{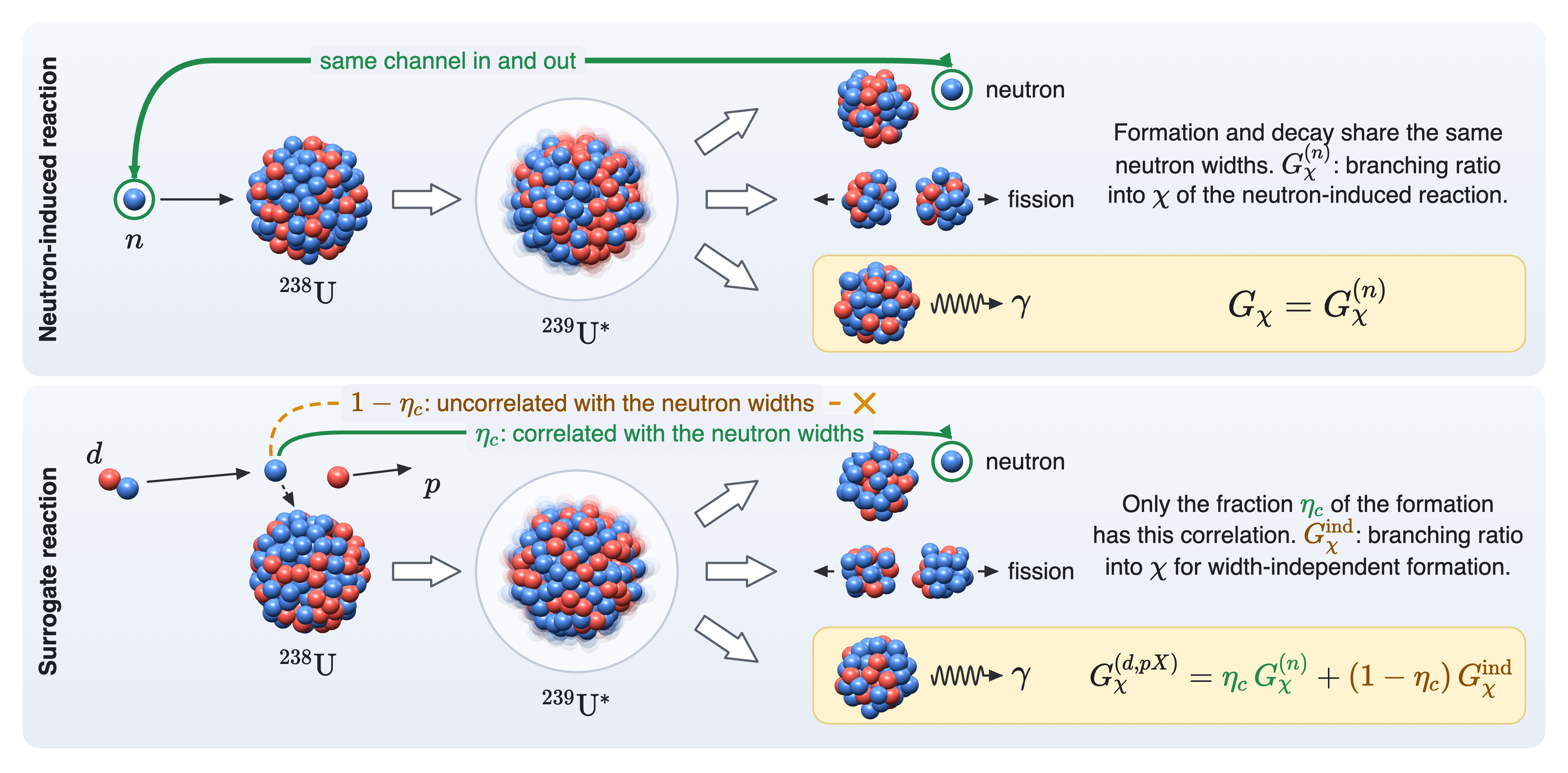}
\caption{Schematic of the two ways of forming the compound nucleus, not to scale. A free neutron arrives from infinity and its wave function inside the target is the regular optical solution $u_c$. In $(d,pX)$ the neutron wave function for the observed proton momentum is $\psi_x$. The correlated fraction $\eta_c$ of Eq.~(\ref{eq:eta}) measures how much of the absorption of $\psi_x$ is carried by its component along $u_c$. The branching ratios $G_\chi$ are those of Eq.~(\ref{eq:mix}), shown for $\gamma$ decay, the channel $\chi$ studied in Sec.~\ref{sec:u238}.}
\label{fig:schematic}
\end{figure*}

The population says how much compound nucleus is formed at each $j_{xA}^\pi$, not with which weights its levels are formed. To find these weights I compare the radial function $\psx$ with the wave function of a free neutron, the regular solution $u_c$ of the same partial wave in the same optical potential at the same energy. The two obey
\begin{align}
\big[E_x-K_{l_x}-U_x^c\big]\,u_c(r_x)&=0 ,\label{eq:hom}\\
\big[E_x-K_{l_x}-U_x^c\big]\,\psx(r_x)&=\qx(r_x) ,\label{eq:inhom}
\end{align}
with $K_{l_x}$ the radial kinetic-energy operator, $U_x^c$ the optical potential in channel $c$, which depends on $j_{xA}$ through the spin-orbit term, and $\qx$ the radial component of the post-form source $q$ in Eq.~(\ref{eq:psix}). The function $u_c$ is what an optical-model calculation of neutron scattering from $A$ gives. It describes a neutron sent in from infinity and scattered with the optical $S$-matrix element $\bar S_c$, whereas $\psx$ has no incoming wave. Figure~\ref{fig:schematic} illustrates the two situations.

Three matrix elements of the absorptive potential can be formed with these functions,
\begin{equation}
\begin{gathered}
\langle u_c|W_x^c|u_c\rangle ,\qquad
\langle\psx|W_x^c|\psx\rangle ,\\
\langle u_c|W_x^c|\psx\rangle ,
\end{gathered}
\label{eq:w3}
\end{equation}
The first is the absorption of a free neutron. By flux conservation the transmission coefficient of the optical model is $T_c=1-|\bar S_c|^2=-(8/\hbar v_x)\langle u_c|W_x^c|u_c\rangle$ when $u_c$ is normalized to $\frac{i}{2}[H_{l_x}^{(-)}-\bar S_cH_{l_x}^{(+)}]$ at large distance, with $v_x$ the relative velocity and $H_{l_x}^{(\pm)}$ the outgoing and incoming Coulomb-Hankel functions. The second is the nonelastic breakup of Eq.~(\ref{eq:neb}). The third, the absorption-weighted overlap of the two waves, is the central quantity of this paper. The first two give the mean absorption for each entrance. They do not tell whether the neutron in $(d,pX)$, like a free neutron, forms preferentially the compound levels that have a large width in channel $c$, which is what the weights $w_\lambda$ of Eq.~(\ref{eq:Gw}) depend on. The third measures this, and its relation to the levels is derived below.

To connect the third matrix element with the weights of individual levels, I use the description of Kawai, Kerman, and McVoy~\cite{Kawai1973}, in which the space of states is divided into the open channels and the compound configurations. The scattering amplitude fluctuates as the energy passes through successive compound resonances. The optical potential describes the amplitude averaged over an energy interval that contains many levels, and its imaginary part accounts for the flux that goes into these levels. A compound level $\lambda$ is coupled to channel $c$ by the residual interaction. Projected on the channel, this coupling is a radial function $\mathcal{V}_\lambda(r_x)$, the form factor of the level. Formally $\mathcal{V}_\lambda(r_x)=\langle\Phi_\lambda|V_{\rm res}|r_x\,c\rangle$, with $\Phi_\lambda$ the compound state of level $\lambda$ and $V_{\rm res}$ the residual interaction. For a nucleus such as $^{239}$U at the neutron separation energy the form factor of a single level cannot be calculated. It is not needed here. The quantities below are averages over many levels, and those that involve channel $c$ require only the level average $\langle\mathcal{V}_\lambda^*(r_x')\mathcal{V}_\lambda(r_x)\rangle$, which is related to the absorptive potential below. The level decays into $c$ through the overlap of its form factor with the channel wave function $u_c$, and it is formed in $(d,pX)$ through the overlap with the neutron wave function $\psx$. The partial-width amplitude and the formation amplitude are therefore~\cite{Kerman1979}
\begin{equation}
\begin{split}
g_{\lambda c}&=\int \mathcal{V}_\lambda(r_x)\,u_c(r_x)\,dr_x ,\\
\Mx&=\int \mathcal{V}_\lambda(r_x)\,\psx(r_x)\,dr_x ,
\end{split}
\label{eq:amps}
\end{equation}
so that the partial width is $\Gamma_{\lambda c}\propto|g_{\lambda c}|^2$. The two amplitudes give the two weights of Eq.~(\ref{eq:Gw}). For isolated levels a neutron incident in channel $c$ forms level $\lambda$ with $w_\lambda\propto\Gamma_{\lambda c}\propto|g_{\lambda c}|^2$, which leads to $G_\chi^{(n)}$ of Eq.~(\ref{eq:Gn}). The $(d,pX)$ reaction forms it with $w_\lambda\propto\summ|\Mx|^2$. The two amplitudes are projections of the same random function $\mathcal{V}_\lambda$ on two different radial functions. If $\psx$ were proportional to $u_c$ in the region where the form factors act, $\Mx$ would be proportional to $g_{\lambda c}$ level by level, and the $(d,pX)$ reaction would form the levels with weights proportional to $\Gamma_{\lambda c}$, exactly as a neutron does. For one level $g_{\lambda c}$ and $\Mx$ are two numbers. Over many levels they form two sets of numbers, and their correlation is measured by the average of their product at fixed spin projections. Inserting Eq.~(\ref{eq:amps}), and treating $u_c$ and $\psx$ as constant across the averaging interval, so that only $\mathcal{V}_\lambda$ changes from level to level, gives
\begin{equation}
\begin{split}
\langle\Mx g_{\lambda c}^*\rangle=\iint&u_c^*(r_x')\,\langle\mathcal{V}_\lambda^*(r_x')\mathcal{V}_\lambda(r_x)\rangle\\
&\times\psx(r_x)\,dr_x\,dr_x' .
\end{split}
\label{eq:cov}
\end{equation}
The average over the levels thus becomes an overlap of the two radial functions, weighted with the average of the form factors. When this overlap vanishes, the covariance of the two amplitudes vanishes. In general the two radial functions are neither proportional nor orthogonal, and Eq.~(\ref{eq:eta}) below normalizes the overlap with the absorption of each wave.

In the theory of Ref.~\cite{Kerman1979} the covariance of the form factors over the levels is local and proportional to $W_{\rm fus}^c$, $\langle \mathcal{V}_\lambda^*(r_x)\mathcal{V}_\lambda(r_x')\rangle\propto-W_{\rm fus}^c(r_x)\,\delta(r_x-r_x')$. The local covariance, inserted into Eq.~(\ref{eq:cov}) and into the corresponding averages of $|g_{\lambda c}|^2$ and $|\Mx|^2$, turns the three level averages into the three matrix elements of Eq.~(\ref{eq:w3}) with $W_x^c$ replaced by $W_{\rm fus}^c$,
\begin{equation}
\begin{split}
\langle|g_{\lambda c}|^2\rangle&\propto-\langle u_c|W_{\rm fus}^c|u_c\rangle ,\\
\langle|\Mx|^2\rangle&\propto-\langle\psx|W_{\rm fus}^c|\psx\rangle,\!\\
\langle\Mx g_{\lambda c}^*\rangle&\propto-\langle u_c|W_{\rm fus}^c|\psx\rangle .
\end{split}
\label{eq:avg}
\end{equation}
The first is the probability that a free neutron forms the compound nucleus, the second the compound formation in $(d,pX)$, and the third the covariance of formation and decay. The proportionality suggests the definition
\begin{equation}
\eta_c=\frac{\summd\big|\langle u_c|W_{\rm fus}^c|\psx\rangle\big|^2}{\langle u_c|W_{\rm fus}^c|u_c\rangle\,N_c}
\label{eq:eta}
\end{equation}
with $N_c$ the compound formation in channel $c$ defined in Eq.~(\ref{eq:F}). Numerator and denominator are both quadratic in $u_c$ and in $\psx$, so that $\eta_c$ does not depend on their normalization. Viewed as vectors with the inner product $\int f_1^*(-W_{\rm fus}^c)\,f_2\,dr_x$, the two radial functions enclose an angle whose squared cosine is $\eta_c$, thus $0\le\eta_c\le1$. The ratio $\eta_c$ has a direct reading. For each set of spin projections, writing $\psx=z u_c+\psi_\perp$, with a coefficient $z$ and $\langle u_c|W_{\rm fus}^c|\psi_\perp\rangle=0$, the absorption of $\psx$ separates into the absorption of the two parts without a cross term, and $\eta_c$ is the fraction of the absorption in this partial wave that is carried by the part of the wave function proportional to the neutron scattering wave. At a fixed proton angle $\psx$ is the coherent sum of Eq.~(\ref{eq:coh}). After integration over the proton angle the pairs of three-body channels in Eq.~(\ref{eq:nebE}) no longer interfere, and the same projection on $u_c$ is made for each $R_x^{\alpha_{\rm in},\alpha_{\rm out}}$ separately. I call $\eta_c$ the correlated fraction and $1-\eta_c$ the uncorrelated fraction. The correlated fraction $\eta_c$ equals one when $\psi_\perp$ carries no absorption.

For the decay I adopt the following working hypothesis. The part of the formation carried by $z u_c$ populates compound levels as a neutron in channel $c$ does, and the part carried by $\psi_\perp$ populates them with an amplitude that is statistically independent of all their partial widths, which is uncorrelated formation. The branching ratio into channel $\chi$ of the compound nucleus formed in the surrogate reaction with spin and parity $j_{xA}^\pi$ is then
\begin{equation}
G_\chi^{(d,pX)}(j_{xA}^\pi)=\eta_c\,G_\chi^{(n)}(j_{xA}^\pi)+(1-\eta_c)\,G_\chi^{\rm ind}(j_{xA}^\pi) ,
\label{eq:mix}
\end{equation}
with $c$ the ground-state neutron channel of that $j_{xA}^\pi$. The two branching ratios on the right are those of Eqs.~(\ref{eq:Gn}) and (\ref{eq:Gind}), now defined without the restriction to isolated levels. $G_\chi^{(n)}$ is the energy-averaged compound cross section from $c$ to $\chi$ divided by its sum over all exit channels, including compound elastic scattering. $G_\chi^{\rm ind}$ is the same ratio when the levels are formed independently of their widths. The formation amplitude of each level is then random and unrelated to its decay amplitudes, as when the levels are fed by $\beta$ decay, and the formation process is too weak to change the widths. Figure~\ref{fig:schematic} summarizes Eq.~(\ref{eq:mix}). A compound nucleus formed by a neutron decays with $G_\chi^{(n)}$. In $(d,pX)$ the fraction $\eta_c$ of the formation decays in the same way, and the fraction $1-\eta_c$, formed independently of the widths, decays with $G_\chi^{\rm ind}$. Both contain the fluctuations of the widths completely, and for isolated levels they reduce to Eqs.~(\ref{eq:Gn}) and (\ref{eq:Gind}). The decay probability measured in coincidence with the spectator is the population-weighted sum
\begin{equation}
P_\chi(E^*)=\sum_{j_{xA}^\pi}F(j_{xA}^\pi)\,G_\chi^{(d,pX)}(j_{xA}^\pi) ,
\label{eq:P}
\end{equation}
at the excitation energy $E^*=S_n+E_x$.

Equation~(\ref{eq:mix}) is exact in three cases. When $\eta_c=1$, the $(d,pX)$ reaction forms the levels as a neutron does. When the formation amplitudes are independent of all the widths, it forms them as $\beta$ decay does. For isolated levels it is exact also in between, whenever the formation amplitude of each level is $\Mx=z\,g_{\lambda c}+r_\lambda$ with $r_\lambda$ independent of all the widths. The weight $|\Mx|^2$ then splits on average into a part proportional to $\Gamma_{\lambda c}$ and a part unrelated to the widths, which is Eq.~(\ref{eq:mix}). In the overlapping-resonance limit of Ref.~\cite{Kerman1979} it corresponds to their fluctuation cross section with the correlation term kept. Between these cases it is not a theorem. The identification of the covariance of the form factors with $-W_{\rm fus}^c$ is correct only to leading order in the share of one channel in the total width, because unitarity makes the transmission coefficient a nonlinear function of the average partial width divided by the level spacing. In addition, the amplitude formed with $\psi_\perp$ has zero covariance with $g_{\lambda c}$, and this does not by itself make it independent of the partial-width amplitudes of all channels. Between the limits Eq.~(\ref{eq:mix}) is therefore a working hypothesis. The application of Sec.~\ref{sec:u238} lies close to the limit $\eta_c=1$ wherever $G_\chi^{(n)}$ and $G_\chi^{\rm ind}$ differ, so an error in the form of the mixture enters its results only at order $1-\eta_c$.

Equation~(\ref{eq:mix}) assumes that at each $j_{xA}^\pi$ the wave function $\psi_x$ has a component in a single neutron channel, the ground-state channel $c$. This holds for the spin-zero target and the spherical optical potential used in Sec.~\ref{sec:u238}, and it is the form used there. When several neutron channels of the same $j_{xA}^\pi$ are coupled directly, for instance by the rotational excitation of a deformed target, the regular solution $u_c$ for a neutron incident in channel $c$ has components in all the coupled channels. With $u_{c'}$ the corresponding solution for incidence in another channel $c'$, the matrix element $\langle u_c|W_x|u_{c'}\rangle$, which includes the sum over the components, no longer vanishes for $c'\ne c$. By flux conservation, $-(8/\hbar\sqrt{v_cv_{c'}})\langle u_c|W_x|u_{c'}\rangle=(1-\bar S^\dagger\bar S)_{cc'}$, with $v_c$ the velocity in channel $c$. Correlated fractions defined channel by channel ignore these off-diagonal elements. The neutron-induced width-fluctuation problem is solved in the basis that diagonalizes this matrix~\cite{Engelbrecht1973,Hofmann1975,Kawano2015}, and I use the same basis here. With $\eta_e$ defined by Eq.~(\ref{eq:eta}) for each eigenchannel $e$ of $1-\bar S^\dagger\bar S$, Eq.~(\ref{eq:mix}) generalizes to
\begin{equation}
G_\chi^{(d,pX)}=\sum_e\eta_e\,G_\chi^{(n,e)}+\Big(1-\sum_e\eta_e\Big)G_\chi^{\rm ind} ,
\label{eq:mixcc}
\end{equation}
where $G_\chi^{(n,e)}$ is the branching ratio into $\chi$ for entrance through eigenchannel $e$. The incident waves of different eigenchannels do not overlap in the metric of $W_x$, so that $\sum_e\eta_e\le1$. For a single channel it reduces to Eq.~(\ref{eq:mix}), and for uncoupled channels the eigenchannels are the physical channels. It is needed when the deformation of $^{238}$U is treated in a coupled-channels calculation, which is left for future work.

\section{Application to $^{238}$U$(d,pX)$}
\label{sec:u238}

As an example, I apply Eqs.~(\ref{eq:eta}) and (\ref{eq:mix}) to $^{238}$U$(d,pX)$. This reaction was measured at $E_d=15$ MeV with protons detected at backward angles in coincidence with $\gamma$ rays and fission fragments, and was analyzed in Ref.~\cite{Ducasse2016} with the breakup model used here. That analysis calculated the breakup-fusion cross section, the part of the nonelastic breakup assigned to compound formation. That calculation neglected the intrinsic spins, so the spin of the compound nucleus was the orbital angular momentum $l_x$ of the absorbed neutron. Here I include the intrinsic spins, so that the compound nucleus has the spin $j_{xA}$, and for each $j_{xA}^\pi$ I calculate both the spin-parity population $F(j_{xA}^\pi)$ of Eq.~(\ref{eq:F}), the share of the compound formation in that $j_{xA}^\pi$, and the correlated fraction $\eta_c$. I consider $E_d=15$ and 18 MeV and the excitation energies $E^*=S_n+0.5$, $S_n+1.0$, and $S_n+1.5$ MeV of $^{239}$U, with $S_n=4.806$ MeV, both integrated over the proton angle and at a laboratory angle of $140^\circ$.

The nonelastic breakup is calculated with the IAV model in the distorted-wave Born approximation~\cite{Lei2015a}, in the prior form, which gives the same $\psi_x$ as the post form~\cite{Lei2015b}. The deuteron-target potential is that of An and Cai~\cite{An2006}, the proton-target and neutron-target potentials are those of Han \textit{et al.} for actinides~\cite{Han2010}, and the neutron-proton interaction is a Gaussian that reproduces the deuteron binding energy. The neutron-target potential includes its spin-orbit term, which shifts the population between the two spins $j_{xA}=l_x\pm1/2$ of each partial wave. To simplify the calculation, the distorted wave of the proton is computed without its spin-orbit term. Radial integrals extend to 100 fm, and partial waves up to 30 are included in the entrance and exit channels. For $W_{\rm fus}^c$ in Eqs.~(\ref{eq:F}) and (\ref{eq:eta}) I use two definitions, the complete imaginary part of the neutron-target potential, and a separate compound-formation potential $W^{\rm CN}$, constructed as in Ref.~\cite{Ducasse2016} so that it reproduces the compound-nucleus formation cross section of $n+^{238}$U, following Ref.~\cite{Udagawa1985}. In the present calculation $W^{\rm CN}$ accounts for most of the nonelastic breakup at all the energies considered. In both cases $\psi_x$ is computed with the complete optical potential.

\begin{figure*}
\includegraphics[width=\textwidth]{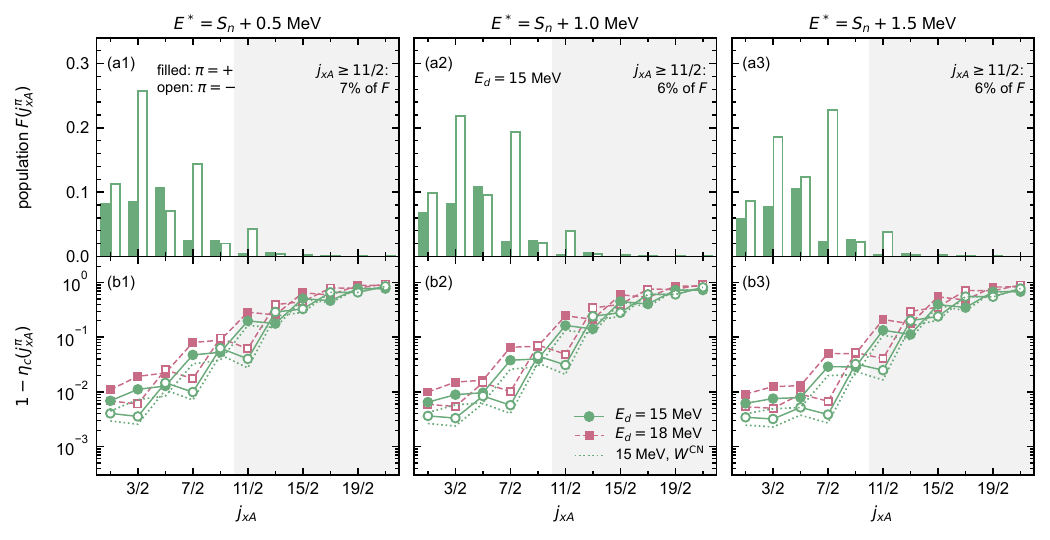}
\caption{Formation of $^{239}$U$^*$ in $^{238}$U$(d,pX)$ at a proton laboratory angle of $140^\circ$, for the three excitation energies given at the top. Filled symbols and bars are for positive parity, open ones for negative parity. The shaded region marks $j_{xA}\ge11/2$. (a) Population $F(j_{xA}^\pi)$ at $E_d=15$ MeV, normalized to unit sum. (b) Uncorrelated fraction $1-\eta_c$ at 15 MeV (circles) and 18 MeV (squares) with the complete absorptive potential, and at 15 MeV with the compound-formation potential $W^{\rm CN}$ (dotted lines).}
\label{fig:eta}
\end{figure*}

Figure~\ref{fig:eta} shows the formation for the proton outgoing at $140^\circ$ in the laboratory. Its three columns are the three excitation energies, $S_n+0.5$, $S_n+1.0$, and $S_n+1.5$ MeV, and the digit 1, 2, or 3 in each panel label gives the column. The upper row, Figs.~\ref{fig:eta}(a1)--\ref{fig:eta}(a3), gives the population $F(j_{xA}^\pi)$ at $E_d=15$ MeV, and the lower row, Figs.~\ref{fig:eta}(b1)--\ref{fig:eta}(b3), the uncorrelated fraction $1-\eta_c$ at both deuteron energies. At all three energies the population lies almost entirely at $j_{xA}\le9/2$, and at these spins the $(d,pX)$ reaction forms the compound nucleus nearly as a free neutron does. The uncorrelated fraction is of order 1\% at the most populated spins and at most about 10\% up to $j_{xA}=9/2$. It is somewhat larger at 18 MeV than at 15 MeV and changes little with the excitation energy. Above $j_{xA}=9/2$ it grows with spin, and it exceeds one half only at $j_{xA}\ge15/2$, at spins that hold at most 2\% of the population. The growth has a simple cause. At high spin a free neutron in the ground-state channel has a large orbital angular momentum and reaches the nucleus only by tunneling through the centrifugal barrier, whereas in $(d,pX)$ the deuteron brings the neutron past the barrier. The two neutrons are therefore absorbed at different radii.

\begin{figure*}
\includegraphics[width=\textwidth]{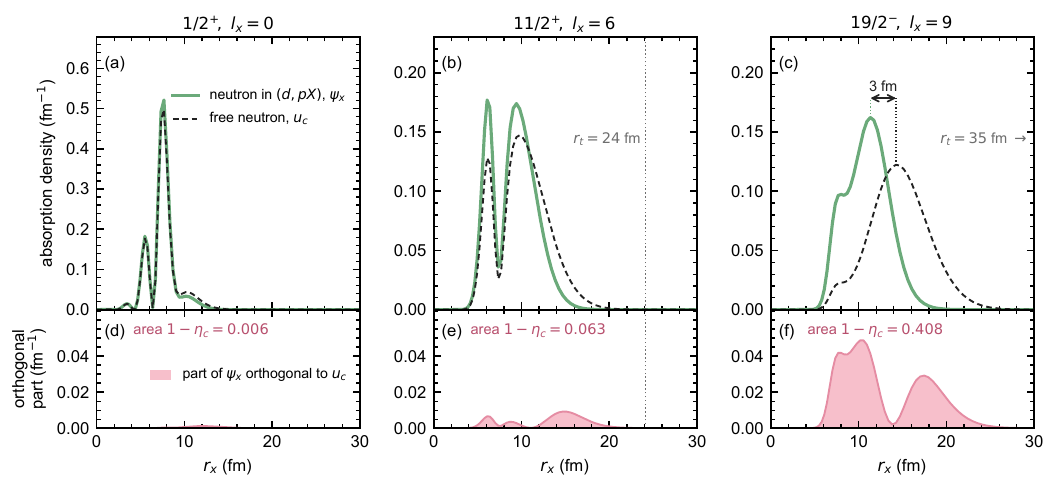}
\caption{Radial absorption densities in $^{238}$U$(d,pX)$ at $E_d=15$ MeV and $E^*=S_n+1.5$ MeV, integrated over the proton angle, with the complete imaginary potential, for three ground-state neutron channels. (a)--(c) Absorption density of the neutron in $(d,pX)$, $-W_x^c|R_x^{\alpha_{\rm in},\alpha_{\rm out}}|^2$ summed over the pairs of three-body channels of Eq.~(\ref{eq:nebE}) that contribute to the channel (solid), and of a free neutron in the same partial wave, $-W_x^c|u_c|^2$ (dashed), each normalized to unit area. (d)--(f) Absorption density of the component $\psi_\perp$ of $\psi_x$ orthogonal to $u_c$, on one scale and normalized as the solid line, so that its area is the uncorrelated fraction $1-\eta_c$. Where $\psi_x$ is small, $\psi_\perp$ is close to $-z\,u_c$, which gives the outer lobe in (f). The double arrow in (c) marks the distance between the two maxima, and $r_t$ is the outer classical turning point of the partial wave.}
\label{fig:density}
\end{figure*}

To see how the orbital angular momentum changes the two wave functions, Fig.~\ref{fig:density} compares where the two neutrons are absorbed in three partial waves, $l_x=0$, 6, and 9, at $E_d=15$ MeV and $E^*=S_n+1.5$ MeV after integration over the proton angle. In the upper row the absorption density of the neutron in $(d,pX)$ is compared with that of a free neutron in the same partial wave. The lower row shows, on one scale, the absorption density of the component $\psi_\perp$ of Sec.~\ref{sec:theory}, the part of $\psi_x$ orthogonal to $u_c$, whose area is $1-\eta_c$. For $l_x=0$ the two densities coincide [Fig.~\ref{fig:density}(a)], and $\psi_\perp$ is too small to be seen on the common scale [Fig.~\ref{fig:density}(d)]. Most of its small area lies beyond 10 fm, in the outer tail of the absorptive potential. The reason is the form of the Green's function in Eq.~(\ref{eq:psix}). At radii smaller than those at which the source $q$ acts, $\psi_x$ is the regular solution $u_c$ times a constant. The source needs the deuteron, which is absorbed at the nuclear surface, so it acts mainly at and beyond the surface, outside most of the region where an $s$-wave neutron is absorbed. Because this proportionality holds point by point, $\eta_c\approx1$ does not depend on taking $W_{\rm fus}^c$ as the measure of the form-factor covariance in Eq.~(\ref{eq:avg}). Taking $W^{\rm CN}$ instead of the complete imaginary potential lowers $1-\eta_c$ by about a third [dotted lines in Fig.~\ref{fig:eta}(b)]. It removes only a small part of the absorption, but this part lies in the outer tail, where the two waves differ.

At high $l_x$ the two densities separate [Figs.~\ref{fig:density}(b) and \ref{fig:density}(c)]. At $r_x=8$ fm the centrifugal barrier $\hbar^2l_x(l_x+1)/2\mu r_x^2$, with $\mu$ the neutron-target reduced mass, is 14 MeV for $l_x=6$ and 29 MeV for $l_x=9$, far above the neutron energies of 0.5 to 1.5 MeV, and the whole region of absorption lies inside the outer classical turning point. A free neutron reaches this region only by tunneling in from outside, so that $u_c$ grows steeply with radius and is absorbed mainly in the outer tail of the absorptive potential. The neutron in $(d,pX)$ does not come in from outside. The deuteron brings it to the target, and the source $q$ of Eq.~(\ref{eq:psix}) produces it within the region of absorption, which is the Trojan-horse effect of Refs.~\cite{Lei2019a,Lei2026thm}. For $l_x=9$ its absorption density peaks 3 fm inside that of the free neutron [Fig.~\ref{fig:density}(c)], and $\psi_\perp$ carries 41\% of its absorption [Fig.~\ref{fig:density}(f)].

Whether these departures of $\eta_c$ from one matter depends on how the levels decay, which requires $G_\gamma^{(n)}$ and $G_\gamma^{\rm ind}$ for each $j_{xA}^\pi$. The standard width-fluctuation formulas give the first but not the second, so both are computed by sampling the compound levels directly, as in the statistical-model calculations of Refs.~\cite{Verbaarschot1985,Kawano2015}. For each $j_{xA}^\pi$, 300 levels are coupled to all open channels with Gaussian random amplitudes, so that the partial widths follow the Porter-Thomas distribution, and the mean squares of the amplitudes reproduce the transmission coefficients $T_{c'}\simeq2\pi\langle\Gamma_{\lambda c'}\rangle/D$, with $D$ the mean level spacing at the given excitation energy and $j_{xA}^\pi$. The ratio without width fluctuations is $G_\gamma^{\rm HF}=T_\gamma/\sum_{c'}T_{c'}$. The two branching ratios are averaged over 400 such samples. The neutron channels are those of the 58 states of $^{238}$U below 1.6 MeV~\cite{Capote2009}, with transmission coefficients from the same neutron-target potential as in the breakup calculation, obtained from a single-channel optical-model calculation~\cite{Thompson1988}. The $\gamma$ transmission coefficient of each $j_{xA}^\pi$ is $2\pi\langle\Gamma_\gamma\rangle/D(E^*,j_{xA},\pi)$, where the average radiative width is 23.6 meV and $D$ is the mean level spacing, the inverse of the level density. The level density is taken proportional to $\exp[E^*/(0.40~{\rm MeV})]\,(2j_{xA}+1)\exp[-(j_{xA}+1/2)^2/2s_{\rm cut}^2]$, a constant-temperature form with a nuclear temperature of 0.40 MeV and a spin distribution with spin-cutoff parameter $s_{\rm cut}=6.4$, normalized to the $s$-wave spacing of 20.3 eV at $S_n$~\cite{Capote2009}. This transmission coefficient is shared among 40 channels, so that the $\gamma$ width, a sum over many transitions, hardly fluctuates. Fission is included as 40 channels whose total transmission is scaled so that the ratio of fission to capture of the neutron-induced reaction reproduces the evaluated one~\cite{Brown2018}. The quantity reported is the probability that the first decay step is a $\gamma$ emission.

\begin{figure*}
\includegraphics[width=\textwidth]{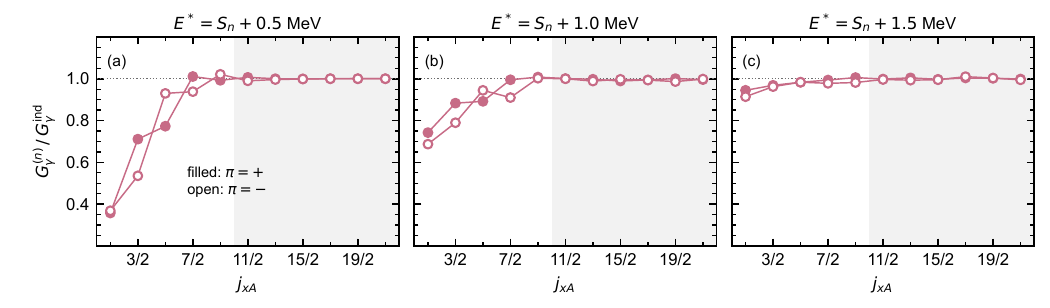}
\caption{Ratio of the $\gamma$ branching ratio of $^{239}$U$^*$ for formation by a neutron in the ground-state channel, $G_\gamma^{(n)}$, to that for uncorrelated formation, $G_\gamma^{\rm ind}$, at each $j_{xA}^\pi$, for the three excitation energies given at the top. Filled symbols are for positive parity, open ones for negative parity. The shaded region marks $j_{xA}\ge11/2$. The uncorrelated fraction affects the decay only where this ratio differs from one [Eq.~(\ref{eq:mixdiff})]. The ratio does not depend on the deuteron energy or on the proton angle.}
\label{fig:decay}
\end{figure*}

With $\eta_c$ and the two branching ratios in hand, the question is how much the departure of $\eta_c$ from one found above changes the decay. Writing the mixture of Eq.~(\ref{eq:mix}) as the neutron-induced branching ratio plus a correction,
\begin{equation}
G_\gamma^{(d,pX)}=G_\gamma^{(n)}+(1-\eta_c)\big(G_\gamma^{\rm ind}-G_\gamma^{(n)}\big) .
\label{eq:mixdiff}
\end{equation}
shows that this correction is the product of two factors. The first, $1-\eta_c$, says how far the formation in $(d,pX)$ departs from that by a neutron, and Fig.~\ref{fig:eta}(b) shows it. The second, $G_\gamma^{\rm ind}-G_\gamma^{(n)}$, says whether such a departure changes the decay at all. It is a property of the compound nucleus alone, and Fig.~\ref{fig:decay} shows it as the ratio of the two branching ratios. The two branching ratios differ where the ground-state channel carries a large share of the total width, at low spin and close to $S_n$ (Fig.~\ref{fig:decay}). A neutron in that channel forms preferentially the levels with a large width in it, and these levels are also the ones most likely to emit the neutron back into it, so that formation by a neutron lowers the $\gamma$ branching. For $1/2^+$ at $S_n+0.5$ MeV, where the ground-state channel carries most of the total transmission, $G_\gamma^{(n)}$ lies below $G_\gamma^{\rm ind}$ by a factor of 2.8. The difference disappears in two directions. With rising energy the ground-state channel becomes more transparent, but other channels open faster. Its transmission coefficient grows only slowly with energy, while neutron emission to more and more excited states of $^{238}$U becomes possible and fission opens, so that its share of the total transmission becomes small by $S_n+1.5$ MeV. With rising spin a level still emits neutrons, but not back into the ground state of $^{238}$U. A level of spin $11/2$, for instance, reaches the ground state only by a neutron with $l_x=5$ or 6, which must cross the centrifugal barrier discussed above, but reaches the $4^+$ state at 0.15 MeV with $l_x=1$ or 2. From $j_{xA}=9/2$ upward the ground-state width is a negligible part of the total width, which is set by $\gamma$ emission and by neutron emission to excited states of the target. In both directions the levels are no longer selected by their width in the ground-state channel, and the way they are formed no longer affects their decay. The barrier that lowers $\eta_c$ at high spin thus also removes the effect of $\eta_c<1$ on the decay. At $j_{xA}\le5/2$, where the two branching ratios differ, the uncorrelated fraction is 0.3\% to 2.5\%. The resulting change of $P_\gamma$ relative to $\eta_c=1$ comes almost entirely from $j_{xA}\le5/2$. In all four kinematic settings the mixture is therefore the neutron-induced branching ratio at every $j_{xA}^\pi$, and $P_\gamma$ is that for $\eta_c=1$ to a fraction of a percent.

The $\gamma$-decay probability measured in coincidence with the proton follows from Eq.~(\ref{eq:P}). I compare three choices of branching ratio at each $j_{xA}^\pi$. They are the mixture of Eq.~(\ref{eq:mix}) with the computed $\eta_c$, the ratio without width fluctuations, $G_\gamma^{\rm HF}$, and the branching ratio for uncorrelated formation, $G_\gamma^{\rm ind}$. Since $\eta_c$ is close to one wherever $G_\gamma^{(n)}$ and $G_\gamma^{\rm ind}$ differ, the compound nucleus formed in $(d,pX)$ decays with the width-fluctuation correction of the neutron-induced reaction. Just above $S_n$ this puts $P_\gamma$ tens of percent above the value obtained without width fluctuations, the choice of Ref.~\cite{Forssen2007}, and tens of percent below the value for uncorrelated formation, the choice of Refs.~\cite{Bouland2019,Thapa2026}, in all four kinematic settings. At $S_n+1.5$ MeV, where fission and many inelastic neutron channels are open, the three choices agree. The correction is positive, although the width-fluctuation correction of the neutron-induced reaction lowers capture, because the two concern different spins. A neutron below 1 MeV forms mainly $j_{xA}\le3/2$, where the strong ground-state channel biases the levels toward large neutron widths. The $(d,pX)$ reaction also populates higher spins, whose decay is dominated by a few inelastic neutron channels, and the Porter-Thomas fluctuations of these few widths raise the average $\gamma$ branching~\cite{Gorton2025}. These differences between the choices hardly change when the spin-cutoff parameter $s_{\rm cut}$ of the level density is varied from 5 to 8 or when the $\gamma$ cascade is followed to the end, although the probabilities themselves change considerably.

The measured $\gamma$-decay probabilities of Ref.~\cite{Ducasse2016}, read from the figures of that work, do not discriminate between the three choices of branching ratio. At $S_n+0.5$ MeV they lie above all three calculations. At $S_n+1.5$ MeV they agree with the probability that the first decay step is a $\gamma$ emission in all three calculations, and lie above the probability of capture obtained by following the $\gamma$ cascade to the end. Near $S_n$ the difference between data and calculation is larger than the effect studied here, and a population at higher spin would raise all three calculations alike. This is the discrepancy already noted in Ref.~\cite{Ducasse2016}, where reproducing the measured $\gamma$-decay probabilities required a spin distribution with a considerably higher mean than the reaction calculation gives, and it is not resolved by the present work.

\section{Conditions and limitations}
\label{sec:discussion}

The statement that the compound nucleus formed in $(d,pX)$ decays with the branching ratios $G_\chi^{(n)}$ of formation by a neutron rests on four conditions, which are collected here.

The first concerns the absorptive potential. Equation~(\ref{eq:eta}) takes $W_{\rm fus}^c$ as the potential that describes compound formation. An optical potential fitted to scattering also absorbs flux into direct inelastic channels~\cite{Hussein2017}, and what fraction of the nonelastic breakup is compound formation is a matter of definition, not an observable. The two definitions used here differ in how much of the absorption is counted as compound formation, and they give uncorrelated fractions that differ by a third and the same width-fluctuation correction. The absolute probabilities differ by a few percent between the two, through the population $F(j_{xA}^\pi)$ and not through $\eta_c$.

The second is the spherical optical potential. The target $^{238}$U is strongly deformed, and the neutron channels built on its rotational band are coupled directly, which is the situation of Eq.~(\ref{eq:mixcc}). For the neutron-induced reaction on $^{238}$U, Kawano \textit{et al.} found that treating this coupling with the transformation of Ref.~\cite{Engelbrecht1973} increases compound inelastic scattering and changes the capture and fission cross sections by less than 2\% in the energy range considered here~\cite{Kawano2016}. For the surrogate reaction the corresponding calculation requires the breakup wave function with target excitation, which distributes the source over the eigenchannels differently from an incident neutron. That calculation is not attempted here, and the present results are those of the single-channel description of $\psi_x$.

The third is the status of Eq.~(\ref{eq:mix}). It is exact for $\eta_c=1$ and for formation independent of all the widths, and between these limits it is a working hypothesis. For the present application this matters little, because $\eta_c$ is so close to one that the mixture is used almost entirely in its limit $\eta_c=1$, which is exact.

The fourth is the decay model. The level density, the radiative strength, and the fission channels are schematic, and the absolute decay probabilities are not predictions of the quality of an evaluation. The $\gamma$-decay probability of the neutron-induced reaction near $S_n$ is nevertheless close to the value implied by the evaluated cross sections~\cite{Brown2018}, and the ratios between the choices of branching ratio are insensitive to the model variations made.

Within these conditions, a surrogate analysis of $(d,pX)$ data that fits a decay model to coincidence probabilities should evaluate the branching ratios at each $j_{xA}^\pi$ with the width-fluctuation correction of a neutron entering through the ground-state channel of that $j_{xA}^\pi$. Omitting the correction on the surrogate side, or computing it for uncorrelated formation, changes the modeled $\gamma$-decay probability by tens of percent just above $S_n$ and by little 1 MeV higher. The correlated fraction is close to one for $(d,pX)$ on a heavy target at these energies because, in the partial waves whose neutron width matters for the decay, the breakup wave and the free-neutron wave differ only in the outer tail of the absorption. This need not hold for other surrogate reactions, including inelastic scattering, for which the overlap has to be computed.

\section{Summary}
\label{sec:summary}

The surrogate method assumes that the compound nucleus formed in $(d,pX)$ and the one formed by a neutron have the same branching ratio at each spin and parity. Near the neutron threshold this holds only if $(d,pX)$ forms the levels with the weights of a neutron, in proportion to their widths in the ground-state neutron channel. I have determined these weights from the energy-averaged wave function of the neutron in $(d,pX)$, by comparing it, where it is absorbed, with the wave function of a free neutron in the same partial wave. The fraction $\eta_c$ of the absorption carried by the component along the free-neutron wave is the fraction of the formation that has the weights of a neutron.

For $^{238}$U$(d,pX)$ at 15 and 18 MeV the comparison shows two regimes, separated by the centrifugal barrier of the neutron partial wave. At low orbital angular momentum the neutron in $(d,pX)$ is absorbed with the same radial distribution as a free neutron. The deuteron is absorbed at the nuclear surface, so the breakup source acts at and beyond the surface, and inside it the breakup wave is the free-neutron wave times a constant. The uncorrelated fraction $1-\eta_c$ is 0.3\% to 2.5\% for spins up to $5/2$. This result rests on the proportionality of the two waves, not on the model of the level average. At high orbital angular momentum a free neutron reaches the nucleus only by tunneling through the centrifugal barrier and is absorbed further out, whereas the deuteron carries the neutron in $(d,pX)$ past the barrier. The two waves then differ, and $\eta_c$ falls as the orbital angular momentum grows.

The same barrier decides whether $\eta_c$ matters. A level of high spin still emits neutrons, but not back into the ground state of the target, so its width in the ground-state channel is a negligible part of its total width, and its decay does not depend on how it was formed. The formation weights matter only where the ground-state channel carries a large share of the total width, at low spin within about 1 MeV of the neutron separation energy, and there $\eta_c$ is close to one. Where $(d,pX)$ forms the levels differently from a neutron, the difference does not reach the decay.

The compound nucleus formed in $(d,pX)$ therefore decays, at each spin and parity, with the width-fluctuation correction of the neutron-induced reaction, and a surrogate analysis of $(d,pX)$ data should use this correction on the surrogate side. Near threshold the choice matters. Just above the separation energy the $\gamma$-decay probability differs by tens of percent from the values obtained without width fluctuations or for uncorrelated formation, the two choices made in previous analyses. One MeV higher, where many more channels are open, the three agree. The measured $\gamma$-decay probabilities of this reaction do not discriminate between them.

The agreement between the branching ratios of $(d,pX)$ and of the neutron-induced reaction found here is a property of the breakup mechanism, in which the neutron is released by a deuteron absorbed at the nuclear surface, and not an assumption. Other surrogate reactions, including inelastic scattering, have different sources and have to be examined separately. The present results are obtained with a spherical optical potential and a single-channel breakup wave function, and the deformation of $^{238}$U will be treated in a separate coupled-channels calculation.

\begin{acknowledgments}
This work was supported by the National Natural Science Foundation of China (Grant Nos.~12475132 and 12535009) and the Fundamental Research Funds for the Central Universities. AI-based tools (large language model assistants) were used for language editing, for consistency checks of the numerical work, and for reviewing the argument. All physics content was verified by the author, who takes full responsibility for it.
\end{acknowledgments}

\bibliography{refs}

\end{document}